\documentclass[aps,prl,twocolumn,showpacs,superscriptaddress,nobibnotes,
10pt]{revtex4-2}
\usepackage[T1]{fontenc} % needed for the letter \DJ (Dokovic) in references.bib
\usepackage{lmodern}
\usepackage{soul}
\usepackage{amssymb,amsmath,dsfont}
\usepackage{bm, graphicx}
\usepackage{amsthm}
\usepackage{mathtools}
\usepackage{array}
\usepackage{bbm}
\usepackage{xcolor}
\usepackage[section]{placeins}
\usepackage{multirow}
\usepackage[normalem]{ulem}
\usepackage{lipsum}

\usepackage[mathscr]{eucal}
\usepackage{color}
\usepackage{hyperref}
\newtheorem{theorem}{Theorem}

\newtheorem{lemma}{Lemma}
\newtheorem{corollary}{Corollary}
\newtheorem{prop}{Proposition}
\newtheorem{conjecture}{Conjecture}

\newcommand{\Tr}{\operatorname{Tr}}
\newcommand{\Span}{\operatorname{span}}

\newcommand{\SN}{\operatorname{SN}}
\newcommand{\SR}{\operatorname{SR}}
\newcommand{\C}{\mathbb{C}}

\newcommand{\one}{\mathbbm{1}}
\newcommand{\V}{\mathcal{V}}
\newcommand{\W}{\mathcal{W}}

\newcommand{\B}{\mathcal{B}}
\newcommand{\bra}[1]{\langle #1|}
\newcommand{\ket}[1]{|#1\rangle}
\newcommand{\braket}[2]{\langle #1|#2\rangle}
\newcommand{\ketbra}[2]{\ket{#1}\bra{#2}}

\definecolor{cadmiumgreen}{rgb}{0.0, 0.42, 0.24}

\begin{document}

\title{Bounding the maximal Schmidt Number of PPT entangled states}

\author{Arnau Diebra}
\email{arnau.diebra@uab.cat}
\affiliation{Grup d'Informació Quàntica, Departament de Física, Universitat Autònoma de Barcelona, 08193 Bellaterra, Spain}
\author{Jordi Romero-Pallejà}
\affiliation{Grup d'Informació Quàntica, Departament de Física, Universitat Autònoma de Barcelona, 08193 Bellaterra, Spain}

\author{Anna Sanpera}
%\email{anna.sanpera@uab.cat}
\affiliation{Grup d'Informació Quàntica, Departament de Física, Universitat Autònoma de Barcelona, 08193 Bellaterra, Spain}
\affiliation{ICREA, Pg.~Llu\'{i}s Companys 23, 08010 Barcelona, Spain}

%\date{\today}

\begin{abstract}
The Schmidt number is one of the most relevant measures of entanglement for bipartite mixed states. Here, we address the long-standing question of what is the maximal Schmidt number that PPT entangled states, i.e., entangled states not detected by the positive partial transposition (PPT) criterion, can have. To this aim, we present a general framework based on the trivial lifting technique applied to quantum states to provide general conditions to certify when the Schmidt number of a PPT state in  $\mathbb{C}^d\otimes\mathbb{C}^d$ is upper bounded by $d-1$.
%in arbitrary dimensions, $\mathbb{C}^d\otimes\mathbb{C}^d$. We provide general conditions to certify when the Schmidt number of these states is upper bounded by $d-1$. 
We show that these conditions are always fulfilled for $d=4$, which ensures that a bipartite PPT state of this dimension cannot have maximal Schmidt number or, equivalently, that all $3$-positive maps from $\B(\mathbb{C}^4)\to\B(\mathbb{C}^4)$ are decomposable. 
\footnote{Upon completion of our manuscript, we became aware that the same result has been independently obtained in Ref.~\cite{Lee2026}.}

\end{abstract}

\maketitle

\noindent\emph{Introduction.}
Entanglement is known to be one of the main distinctive features of quantum physics, if not the most important one, and one of the pillars on which quantum technologies rest. Despite the intense research efforts devoted to it, its full characterization remains elusive, since deciding whether a quantum state is entangled or not is, in general, an NP-hard problem \cite{gurvits_classical_2003}. This hardness is reflected in the existence of entangled states that remain positive under partial transposition, dubbed PPT entangled states, a property they share with separable (non-entangled) states.

A long-standing question in the field is how much entanglement such states can contain, in particular, how large their Schmidt number (SN) can be.  Beyond its intrinsic interest, this question has direct implications for the characterization of positive maps since, by duality, bounding the Schmidt number of PPT states is equivalent to proving that all $k$-positive maps are decomposable. It may also shed light on the nature of their undistillability \cite{Horodecki1998}. For $\mathbb{C}^3\otimes\mathbb{C}^3$, the answer is known, all PPT states have Schmidt number at most two, first conjectured in \cite{PhysRevA.63.050301} and proven fifteen years later in \cite{YANG2016233}. This conjecture has been formally generalized for arbitrary dimension~\cite{christandl2019}
\begin{conjecture}\label{conj:max_SN}
    PPT Entangled states cannot have maximal Schmidt Number.
\end{conjecture}

The conjecture has been proved for specific low dimensional families of states in \cite{cariello2021,park2026,an2026}. 
In higher dimensions, explicit constructions have shown that the Schmidt number of PPT states can grow linearly with $d$ \cite{PhysRevLett.121.200503, Palvertesi19, krebs2024}, and even approach $d$ \cite{johnston2026}. Nevertheless, all efforts to construct highly entangled PPT states have always fallen short of the limit set by this conjecture \cite{krebs2024,krebs2026}. Whether the Schmidt number of PPT entangled states can reach its maximal value $d$ remains open. 

Here we show that this is not the case for $\mathbb{C}^4\otimes\mathbb{C}^4$, a result we formalize in the following theorem. 
\begin{theorem}\label{th:main}
    Every PPT entangled state $\rho$ on ${\C^4\otimes\C^4}$ has ${\SN(\rho)\leq 3}$. Equivalently, any 3-positive linear map $\Lambda:\B(\C^4)\to\B(\C^4)$ is decomposable.
\end{theorem}

In order to prove our main theorem in a self-contained manner, we first briefly introduce all the preliminary concepts used throughout the manuscript, and then detail the trivial lifting procedure and its extension from quantum maps to quantum states. The last part of this work is devoted to providing sufficient conditions to verify Conjecture~\ref{conj:max_SN} in arbitrary dimensions, and to show that these conditions are always met for $d=4$.

\noindent\emph{Preliminaries.} In this work, we consider bipartite states $\rho$ (not necessarily normalized) acting on $\C^d\otimes\C^{d'}$ of arbitrary dimensions, with $d\leq d'$, whose partial transpose is positive semidefinite, $\rho^{T_i}\geq 0$, where $T_i$ denotes transposition w.r.t subsystem $i$.

The entanglement content of a pure state $\ket\psi\in \C^d\otimes\C^{d'}$ is quantified by its Schmidt rank $\SR(\ket\psi)$, which determines how many (and how much) degrees of freedom are entangled between the two parties, traditionally denoted as Alice and Bob. $\SR(\ket\psi)$ corresponds to the number of nonzero coefficients in the Schmidt decomposition of $\ket\psi$, and thus $\SR(\ket\psi)\leq d$. For mixed states, this notion is extended to the Schmidt number (SN)~\cite{Terhal2000},
\begin{equation}
  \SN(\rho)=\min_{\{p_i,\ket{\psi_i}\}}\;\max_i\;\SR(\ket{\psi_i}),
\end{equation}
where the minimum is taken over all decompositions $\rho=\sum_i p_i\ketbra{\psi_i}{\psi_i}$ of $\rho$ into pure states. $\SN(\rho)$ is thus the smallest $k$ such that $\rho$ can be prepared as a mixture of pure states of Schmidt rank at most $k$; consequently, $\SN(\rho)\leq d$. In particular, $\SN(\rho)=1$ when $\rho$ is a convex combination of projectors onto product states, i.e., when $\rho$ is separable. The SN, as any entanglement measure, is invariant under local unitary transformations.

Determining the SN of arbitrary states from its definition is hard as it requires an optimization over all compatible ensembles. However, it can be characterized by means of $k$-positive maps (equivalently by Schmidt number witnesses \cite{PhysRevA.63.050301}). Denoting by $\B(\C^d)$ the set of bounded linear operators acting on $\C^d$, a linear map $\Lambda:\B(\C^d)\to\B(\C^{d'})$ is called $k$-positive if its extension, $(\Lambda\otimes\mathrm{id}_k)$ acting on $\C^d\otimes\C^k$ is positive, that is, if $(\Lambda\otimes\mathrm{id}_k)(X)\geq 0$ for every positive $X\geq 0$ acting on $\C^d\otimes\C^k$. The map $\Lambda$ is completely positive (CP) if it is $k$-positive for every $k$. Entanglement can be detected in this way. A bipartite quantum state $\rho$ is entangled iff there exist a linear map $\Lambda$ such that $(\Lambda\otimes\mathrm{id})(\rho)\ngeq 0$. Equivalently, $\SN(\rho)>k$ if and only if there exit some $k$-positive map that detects it~\cite{Terhal2000}. Correspondingly, 
\begin{equation*}\label{eq:SNcrit}
    \SN(\rho)\leq k\iff\text{no $k$-positive map detects }\rho .
\end{equation*}

To detect the Schmidt number of PPT states, however, $k$-positivity is not enough, $\Lambda$ must also be non-decomposable. A map is called decomposable if and only if $\Lambda=\mathcal{E}_1+\mathcal{E}_2\circ T$, where $\mathcal{E}_1,\mathcal{E}_2$ are CP and $T$ is the transposition map. Decomposable maps cannot detect PPT states since, for any PPT state $\rho$,
\begin{equation}
    (\Lambda\otimes\mathrm{id})(\rho)=(\mathcal{E}_1\otimes\mathrm{id})(\rho)+(\mathcal{E}_2\otimes\mathrm{id})(\rho^{T_A})\geq0,
\end{equation}
as both $\rho$ and $\rho^{T_A}$ are positive semidefinite and $\mathcal{E}_1,\mathcal{E}_2$ are CP. Therefore, every PPT state on $\C^d\otimes\C^{d'}$ has $\SN\leq k$ if and only if every $k$-positive map $\B(\C^d)\to\B(\C^{d'})$ is decomposable.

It is known that all positive maps acting on $\B(\C^2)\to\B(\C^2)$ and $\B(\C^2)\to\B(\C^3)$ are decomposable~\cite{HORODECKI19961}, implying that all PPT states on $\C^2\otimes\C^2$ and $\C^2\otimes\C^3$ are separable. In the same spirit, it was shown in~\cite{YANG2016233} that every $2$-positive map $\B(\C^3)\to\B(\C^3)$ is decomposable, which proves that all two-qutrit PPT states have at most $\SN=2$. These two results confirm Conjecture~\ref{conj:max_SN} for $d=2$ and $d=3$. For $d\geq4$ the conjecture has remained open.

\noindent\emph{The trivial lifting technique.} Our approach builds on the technique developed in~\cite{YANG2016233}, which we briefly review here. The idea behind it is to lower the dimension on which a $k$-positive map acts, until the decomposability of the map reduces to known results on positive maps in low dimensions. To this aim, the basic object needed is the so-called trivial lifting of a map, which embeds a map acting on a lower-dimensional space into a higher-dimensional one. Explicitly, given a linear map $\Phi:\B(\C^{d-p})\to\B(\C^{d'})$ and a set $I\subset\{0,1,\dots,d-1\}$ of $|I|=p$ indices, the $I$-trivial lifting of $\Phi$ is a map acting on $\Phi_{I}:\B(\C^{d})\to\B(\C^{d'})$ defined by
\begin{equation}
    \Phi_I(X) =\Phi(V_I^\dagger XV_I),
\end{equation}
where $V_I:\C^{d-p}\to\C^d$ is the isometry that maps the computational basis of $\C^{d-p}$, onto the basis vectors $\ket{i}$ of $\C^d$ with $i\notin I$. In words, $\Phi_I$ acts trivially over the indices in $I$, that is, $\Phi(\ketbra{i}{j})=0$ whenever $i\in I$ or $j\in I$, and acts as $\Phi$ on the others. The trivial lifting of the map when it is applied to a given state $\rho$ effectively projects the quantum state on Alice's side while keeping Bob's dimensions, that is,
\begin{equation}\label{eq:liftstate}
    (\Phi_I\otimes\mathrm{id})(\rho) = (\Phi_I\otimes\mathrm{id})[(\Pi_I\otimes\one)\rho(\Pi_I\otimes\one)]
 \end{equation}
where $\Pi_I$ denotes the projector onto the indices not in $I$. As can be seen from its construction, the trivial lifting of a map is not unique. It depends on the number $p$ of indices that are added and on the set $I$ where they are placed, and by Eq.~\eqref{eq:liftstate} each choice of $I$ makes $\Phi_I$ act on a different projection of the state. Whatever the choice is, the trivial lifting preserves the two properties that matter for detecting the SN of PPT states. The map $\Phi_I$ is $k$-positive if and only if $\Phi$ is, and decomposable if and only if $\Phi$ is~\cite{YANG2016233}. Furthermore, the power of the trivial lifting relies on the fact that any $k$-positive map $\Lambda:\B(\C^d)\to\B(\C^{d'})$, with $2\leq k\leq\min(d,d')$, can always be decomposed as 
\begin{equation}
  \Lambda = \mathcal{E}+\Phi_I, 
  \label{eq:choi_decomposition}
\end{equation}
where $\mathcal{E}$ is a completely positive map and $\Phi_I$ is a $I$-trivial lifting of a $(k-|I|)$-positive map $\Phi:\B(\C^{d-|I|})\to\B(C^{d'})$~\cite{YANG2016233}. This is known as the Choi decomposition of $\Lambda$. Since $\mathcal{E}$ is CP, $\Phi_I$ inherits the positivity and the decomposability of the original map $\Lambda$. Because a CP map never detects any state, everything that $\Lambda$ detects is detected by $\Phi_I$, which by Eq.~\eqref{eq:liftstate} only acts on a projection of the state.

This was the approach used to bound the SN of PPT states in $\mathbb{C}^{3}\rightarrow\mathbb{C}^3$ where, using the trivial lifting technique, the problem was reduced to check decomposability of a map acting on $B(\mathbb{C}^{2})\rightarrow B(\mathbb{C}^3)$. Recalling  that all maps  $\B(\mathbb{C}^{2})\rightarrow \B(\mathbb{C}^3)$ are decomposable certifies that no PPT of 
$\SN=3$ exist in $\mathbb{C}^{3}\otimes\mathbb{C}^3$ \cite{YANG2016233}. 

This observation follows directly from \eqref{eq:liftstate} and results on the following fact 
\begin{lemma}[\cite{CYT16}]\label{lem:projection}
Let $\rho\geq0$ on $\C^d\otimes\C^{d'}$, let $\V\subseteq\C^d$ be a subspace of dimension $r$. Denoting $\sigma = (\Pi_\V\otimes\one)\rho(\Pi_\V\otimes\one)$ where $\Pi_\V$ is an orthogonal projection onto subspace $\V$. Then
\begin{equation}
    \SN(\rho)\leq \SN(\sigma)+d-r.
\end{equation}
\end{lemma}
\begin{proof}

Let $\SN(\sigma)=s\leq r$. 
%and $k=s+d-r$. 
Let $I\subset\{0,\dots,d-1\}$ be any set of indices, so that $|I|=d-r$, and let $U$ be a unitary on $\C^d$ with $U^\dagger\Pi_\V U = \Pi_I$, which always exists since both projectors have the same rank $r$. Let $\rho' = (U^\dagger\otimes\one)\rho(U\otimes\one)$, whose projection onto the indices which are not in $I$ is
\begin{equation}
    \sigma' = (\Pi_I\otimes\one)\rho'(\Pi_I\otimes\one) = (U^\dagger\otimes\one)\sigma(U\otimes\one).
\end{equation}
 Then $\SN(\sigma')=s$ since local unitaries do not change it. Let $\Lambda$ be any $k$-positive map where $k=s+d-r$, and decompose it as in Eq.~\eqref{eq:choi_decomposition}, then
\begin{equation}
    (\Lambda\otimes\mathrm{id})(\rho') = (\mathcal{E}\otimes\mathrm{id})(\rho') + (\Phi_I\otimes\mathrm{id})(\sigma')\geq0,
\end{equation}
because $\mathcal{E}$ is completely positive, and the $s$-positive map $\Phi_I$ does not detect $\sigma'$. Hence, no $k$-positive map detects $\rho'$ and, consequently, $\SN(\rho)=\SN(\rho')= s+d-r\leq d$.
\end{proof}

\noindent\emph{Decreasing Bob's dimension}. From Lemma~\ref{lem:projection} and taking $r=2$, Conjecture~\ref{conj:max_SN} holds as far as for every PPT state $\rho$ on $\C^d\otimes\C^d$, there exists a two-dimensional subspace $\V\subset\C^2$, whose projection
\begin{equation}\label{eq:sigma}
    \sigma = (\Pi_\V\otimes\one)\rho(\Pi_\V\otimes\one),
\end{equation}
is separable. The projected state is also PPT, since $\sigma^{T_B}=(\Pi_\V\otimes\one)\rho^{T_B}(\Pi_\V\otimes\one)$, and lives on $\V\otimes\C^d\cong\C^2\otimes\C^d$. Hence, bounding the maximal Schmidt number of PPT states reduces to studying the entanglement of the PPT states acting on $\C^2\otimes\C^d$. 
For two-qutrits ($d=3$), every choice of $\V$ works, since any PPT state in $\C^2\otimes\C^3$ is separable. However, for $d\geq 4$, there are PPT entangled states on the projected subspace $\C^2\otimes\C^d$~\cite{HORODECKI1997333}. Therefore, an arbitrary choice of $\V$ will potentially result in $\sigma$ being entangled. Consequently, $\V$ can no longer be chosen independently of $\rho$, and checking whether $\sigma$ is separable has to be assessed by other means.

Our strategy is to decompose the projected state $\sigma$ acting on $\C^2\otimes\C^d$ further acting now on Bob's side, 
until reaching a projection into a subspace of  $\C^2\otimes\C^3$.

Since in the Choi decomposition of Eq.~\eqref{eq:choi_decomposition} the lifted map does not act on the basis elements outside $I$, it is the completely positive part $\mathcal{E}$ which encodes the whole action of $\Lambda$ on them. For states, the equivalent action would be to fix a unit vector $\ket{b}\in\C^{d}$ on Bob's side and search for a decomposition of the form
\begin{equation}
\sigma = \tau+\omega
\end{equation}
such that 
%$\omega$ does not see $\ket{b}$, that is, 
$\omega\ket{ab}=0$ for all $\ket{a}\in\V$. Then, denoting by $\W\subset\C^d$ the orthogonal complement of $\ket{b}$, $\omega$ is supported on $\V\otimes\W\cong\C^2\otimes\C^{d-1}$. That is, $\omega$ plays the role of a state on $\C^2\otimes\C^{d-1}$ trivially lifted into $\C^{2}\otimes\C^d$.

Such a decomposition is not unique, but one natural choice is to take the vectors $\sigma\ket{ab}$ themselves and subtract them from $\sigma$. For this we follow the steps of the method of subtracting product vectors of~\cite{PhysRevLett.80.2261}, in which product vectors in the range of a state are subtracted from it, each with the largest weight that keeps the remainder positive semidefinite. However, in this construction, the vectors $\sigma\ket{a_ib}$ are not in general product vectors. Let $\{\ket{a_0},\ket{a_1}\}$ be a basis of $\V$ such that $\bra{a_0b}\sigma\ket{a_1b}=0$, for instance, two eigenvectors of the positive semidefinite operator
\begin{equation}\label{eq:sigma_b}
    \sigma_b = (\one\otimes\bra{b})\sigma(\one\otimes\ket{b}) = \Tr_B\big[(\one\otimes\ketbra{b}{b})\sigma\big],
\end{equation}
and normalize them such that $\bra{a_ib}\sigma\ket{a_ib}$ equals $0$ or $1$. The substraction along $\ket{b}$ yields $\sigma = \tau+\omega$, with
\begin{equation}\label{eq:tau_subtraction}
    \tau = \sum_{i=0,1}\ketbra{\psi_i}{\psi_i}, \qquad \ket{\psi_i} = \sigma\ket{a_ib}.
\end{equation}
This subtraction has the desired properties. First of all, 
$\omega\ket{a_jb} = \sigma\ket{a_jb}-\sum_{i}\sigma\ketbra{a_ib}{a_ib}\sigma\ket{a_jb} = 0$ for $j=0,1$, consequently, $\omega$ is supported on $\V\otimes\W$. Also, $\omega\geq0$ follows from the positivity of $\sigma$. For any $\ket\varphi\in\C^2\otimes\C^d$, let $\ket\chi=\ket\varphi-\sum_i\braket{\psi_i}{\varphi}\ket{a_ib}$, then
\begin{equation}\label{eq:omega_positivity}
    \bra\varphi\omega\ket\varphi=\bra\varphi\sigma\ket\varphi-\sum_{i=0,1}|\braket{\psi_i}{\varphi}|^2=\bra\chi\sigma\ket\chi\geq0,
\end{equation}
where we have used that $\bra{a_ib}\sigma\ket\varphi=\braket{\psi_i}{\varphi}$, and $\bra{a_ib}\sigma\ket{a_jb}=\delta_{ij}$ whenever $\ket{\psi_i}\neq0$. As in~\cite{PhysRevLett.80.2261}, each $\ket{\psi_i}$ is subtracted with the largest possible weight, since, from Eq.~\eqref{eq:omega_positivity}, $\sigma-\ketbra{\psi_i}{\psi_i}\geq\omega\geq0$, whereas for the particular choice of $\ket{\varphi}=\ket{a_ib}$, $\bra{a_ib}\big(\sigma-\lambda\ketbra{\psi_i}{\psi_i}\big)\ket{a_ib}=1-\lambda<0$ for $\lambda>1$.  

The subtraction along a fixed Bob's state, $\ket{b}$, can be regarded as the Choi decomposition transported to Bob's side, with $\tau$ playing the role of the completely positive part, and $\omega$ that of the trivial lifting. If $\tau$ is separable and $\omega$ is PPT, nothing is lost, since $\sigma$ would be separable whenever $\omega$ is, and $\omega$ lives on the smaller space $\C^2\otimes\C^{d-1}$. This same procedure can be iteratively repeated on Bob's space in $\omega$ until reaching the subspace $\C^2\otimes\C^3$. However, the analogy is not complete. In the Choi decomposition (see Eq.~\eqref{eq:choi_decomposition}), $\mathcal{E}$ is always completely positive and $\Phi$ is always $(k-|I|)$-positive, so the decomposition never fails and it only stops at positive maps that need not be decomposable. On the side of the states, $\tau$ need not be separable and $\omega$ need not be PPT. For instance, if $\sigma$ is a PPT entangled state on $\C^2\otimes\C^4$, then for every $\ket{b}$ either $\tau$ is entangled or $\omega$ is not PPT, since otherwise $\omega$ would be a PPT state on $\C^2\otimes\C^3$, hence separable, and so would be $\sigma=\tau+\omega$. What remains at our disposal is the freedom in the choice of the subspace $\V$ and of Bob's state $\ket{b}$. We show that, for $d=4$, $\V$ and $\ket{b}$ can always be chosen so that $\tau$ is separable and $\omega$ is PPT.

\noindent\emph{Product vector in the kernel.} A decomposition with $\tau$ separable and $\omega$ PPT is always possible when $\sigma$ has a product vector in its kernel, that is, when $\sigma\ket{a_0b}=0$ for some $\ket{a_0}\in\V$ and $\ket{b}\in\C^d$. This situation was considered in~\cite{PhysRevA.61.062302}, where it was shown that a single product vector can then be subtracted from $\sigma$ so that the remainder is a PPT state on $\C^2\otimes\C^{d-1}$. In other words, a product vector in the kernel reduces the separability problem on $\C^2\otimes\C^{d}$ to the same problem on $\C^2\otimes\C^{d-1}$. This is exactly the reduction we are after. The following lemma is Lemma 7 of~\cite{PhysRevA.61.062302}, written in terms of our subtraction.
\begin{lemma}[\cite{PhysRevA.61.062302}]\label{lem:kernel}
    Let $\sigma$ be a PPT state on $\C^2\otimes\C^d$ such that $\sigma\ket{a_0b}=0$ for some unit vectors $\ket{a_0}\in\C^2$ and $\ket{b}\in\C^d$. Then, the subtraction of Eq.~\eqref{eq:tau_subtraction} along $\ket{b}$, with $\V=\C^2$, gives $\sigma=\tau+\omega$, where $\tau$ is either zero or a product operator, and $\omega$ is a PPT state supported on $\C^2\otimes\W\cong\C^2\otimes\C^{d-1}$. In particular, $\sigma$ is separable if $d\leq 4$.
\end{lemma}
\begin{proof}
    We denote by $z^*$ and $\ket{b^*}$ the complex conjugate of a number and a vector, respectively. Let $\ket{a_1}\in\C^2$ be a unit vector such that $\ket{a_0}$ and $\ket{a_1}$ form an orthonormal basis. Since $\sigma$ is PPT and $\ket{a_0b}$ is in its kernel, $\ket{a_0b^*}$ is in the kernel of $\sigma^{T_B}$, that is, $\sigma^{T_B}\ket{a_0b^*}=0$, because $\bra{a_0b^*}\sigma^{T_B}\ket{a_0b^*} = \bra{a_0b}\sigma\ket{a_0b} = 0$. Furthermore,
    \begin{equation}
    \begin{aligned}
        (\bra{a_0}\otimes\one)\sigma\ket{a_1b} &= \big[\bra{a_1b}\sigma(\ket{a_0}\otimes\one)\big]^\dagger \\ &=  \big[(\bra{a_1}\otimes\one)\sigma^{T_B}\ket{a_0b^*}\big]^* = 0.
    \end{aligned}
    \end{equation}
    In the same way,
    \begin{equation}
        (\bra{a_0}\otimes\one)\sigma^{T_B}\ket{a_1b^*} = \big[(\bra{a_1}\otimes\one)\sigma\ket{a_0b}\big]^* = 0.
    \end{equation}
    Thus, defining $\ket{f} = (\bra{a_1}\otimes\one)\sigma\ket{a_1b}$, it follows that
    \begin{equation}
        \begin{aligned}
            \sigma\ket{a_1b} &= \ket{a_1}\otimes\ket{f}, \\
            \sigma^{T_B}\ket{a_1b^*} &= \ket{a_1}\otimes\ket{f^*},
        \end{aligned}
    \end{equation}
    that is, the vectors to be removed from $\sigma$ and from $\sigma^{T_B}$ are product vectors.
    
    If $\braket{b}{f}=0$, then $\sigma\ket{a_1b}=0$ as well, so $\tau=0$ and $\omega=\sigma$ is already supported on $\C^2\otimes\W$. Otherwise, $\sigma_b = \braket{b}{f}\ketbra{a_1}{a_1}$, and the subtraction of Eq.~\eqref{eq:tau_subtraction} along $\ket{b}$ removes the product operator
    \begin{equation}
        \tau = \frac{\ketbra{a_1}{a_1}\otimes\ketbra{f}{f}}{\bra{a_1b}\sigma\ket{a_1b}},
    \end{equation}
    where the denominator accounts for normalization of $\ket{a_1}$ in Eq.~\eqref{eq:tau_subtraction}. Similarly, since $\sigma^{T_B}\ket{a_0b^*}=0$ and $(\one\otimes\bra{b^*})\sigma^{T_B}(\one\otimes\ket{b^*})=\sigma_b$, the substraction along $\ket{b^*}$ of $\sigma^{T_B}$ removes $\ketbra{a_1f^*}{a_1f^*}/{\bra{a_1b}\sigma\ket{a_1b}} = \tau^{T_B}$. Therefore, both $\omega = \sigma-\tau$ and $\omega^{T_B}=\sigma^{T_B}-\tau^{T_B}$ are positive semidefinite, and $\omega$ is supported on $\C^2\otimes\W$. In all cases, $\omega$ is thus a PPT state supported on $\C^2\otimes\W$. If $d\leq4$, it is separable, and so is $\sigma = \tau + \omega$.  
\end{proof}

Coming back to the PPT state $\rho$ on $\C^4\otimes\C^4$,  suppose that it has a product vector $\ket{a_0b}$ in its kernel. If we choose any two-dimensional subspace $\V\subset\C^4$ containing $\ket{a_0}$, the projected state of Eq.~\eqref{eq:sigma} keeps this vector in its kernel, since $\sigma\ket{a_0b}=(\Pi_\V\otimes\one)\rho\ket{a_0b}=0$. Being a PPT state on $\V\otimes\C^4\cong\C^2\otimes\C^4$ with a product vector in its kernel, $\sigma$ is then separable, and Lemma~\ref{lem:projection} with $r=2$ gives $\SN(\rho)\leq 3$. Here the dimension matters. On $\C^d\otimes\C^d$ with $d\geq 5$, the same argument leaves a PPT state $\omega$ on $\C^2\otimes\C^{d-1}$, which need not be separable. Reaching $\C^2\otimes\C^3$ would require repeating the reduction $d-4$ more times, each time with a new product vector in the kernel, and nothing guaranties that such vector exists. We record the $d=4$ case as a corollary.
\begin{corollary}\label{cor:kernel}
 Let $\rho$ be a PPT state on $\C^4\otimes\C^4$ with $\rho\ket{a_0b}=0$, for some nonzero $\ket{a_0},\ket{b}\in\C^4$. Then $\SN(\rho)\leq 3$.   
\end{corollary}

\noindent\emph{No product vector in the kernel.} From now on $\rho$ has no product vector in its kernel. Then $\bra{ab}\sigma\ket{ab}=\bra{ab}\rho\ket{ab}>0$ for every nonzero $\ket{a}\in\V$ and $\ket{b}\in\C^d$, so that $\sigma_b$ of Eq.~\eqref{eq:sigma_b} is positive definite on $\V$, and the subtraction along any $\ket{b}$ removes the two vectors of Eq.~\eqref{eq:tau_subtraction}. For this situation, it was proposed in~\cite{PhysRevA.61.062302} to subtract product vectors from the range of a PPT state on $\C^2\otimes\C^d$ until its kernel is large enough to contain one, and then to reduce the dimension as in Lemma~\ref{lem:kernel}. Two difficulties arise when this procedure is applied to $\sigma$. A product vector $\ket{ef}$ can be subtracted while keeping the PPT property only if $\ket{ef^*}$ lies in the range of $\sigma^{T_B}$, lowering the rank of $\sigma$ or of $\sigma^{T_B}$~\cite{PhysRevA.61.062302}. There is nothing that guarantees that a product vector eventually appears in the kernel. Moreover, $\sigma$ depends on $\V$, and the procedure gives no criterion for choosing $\V$. Here, we look for a single subtraction along |b⟩ that removes all vectors $\ket{ab}$ with $\ket{a}\in\V$ while keeping $\tau$ separable and $\omega$ PPT. 

Since $\tau = \ketbra{\psi_0}{\psi_0} + \ketbra{\psi_1}{\psi_1}$, Eq.~\eqref{eq:tau_subtraction}, it is separable as long as $\ket{\psi_0}$ and $\ket{\psi_1}$ are product vectors. The component of $\ket{\psi_0} = \sigma\ket{a_0b}$ along $\ket{b}$ in Bob's side is $(\one\otimes\bra{b})\ket{\psi_0}=\sigma_b\ket{a_0}\neq 0$, which is orthogonal to $\ket{a_1}$ because $\bra{a_0}\sigma_b\ket{a_1}=0$. Since $\ket{\psi_0}$ lies in $\V\otimes\C^d$ and $\V$ is two-dimensional, $\ket{\psi_0}$ is a product vector if and only if it has no component along $\ket{a_1}$ on Alice's side. Likewise, $\ket{\psi_1} = \sigma\ket{a_1b}$ is a product vector if and only if it has no component along $\ket{a_0}$. Together, these two identities form the conditions of Eq.~\eqref{eq:condition} in the next proposition, which in the proof of Lemma~\ref{lem:kernel} followed from the kernel vector and the PPT property. The next proposition shows that, for a suitable basis of $\V$, they are also necessary for $\tau$ to be separable, and that they make $\omega$ PPT. Imposed directly, they thus reduce the separability problem from $\C^2\otimes\C^d$ to $\C^2\otimes\C^{d-1}$.
\begin{prop}\label{prop:conditions}
    Let $\V\subset\C^d$ be a two-dimensional subspace, and let $\sigma$ be a PPT state on $\C^d\otimes\C^d$ supported on $\V\otimes\C^d$. Let $\ket{b}\in\C^d$ be a unit vector such that $\bra{ab}\sigma\ket{ab}>0$ for every nonzero $\ket{a}\in \V$, let $\W\subset\C^d$ be its orthogonal complement, and let $\sigma=\tau+\omega$ be the subtraction of Eq.~\eqref{eq:tau_subtraction} along $\ket{b}$. Then $\tau$ is separable if and only if there are nonzero $\ket{a_0},\ket{a_1}\in\V$ such that
    \begin{equation}\label{eq:condition}
        (\bra{a_0}\otimes\one)\sigma\ket{a_1b} = (\bra{a_1}\otimes\one)\sigma\ket{a_0b} = 0.
    \end{equation}
    In that case, $\omega$ is a PPT state supported on $\V\otimes\W\cong\C^2\otimes\C^{d-1}$. In particular, $\sigma$ is separable if $d\leq4$.
\end{prop}
\begin{proof}
    Suppose first that Eq.~\eqref{eq:condition} holds. Applying $\bra{b}$ to the first identity gives $\bra{a_0}\sigma_b\ket{a_1}=0$. Moreover, $\ket{a_0}$ and $\ket{a_1}$ are linearly independent, since $\ket{a_1}=\gamma\ket{a_0}$ would give $\gamma\bra{a_0b}\sigma\ket{a_0b}=0$, which contradicts our assumptions. Then they form a basis of $\V$ that, without loss of generality, we can rescale so that $\bra{a_i}\sigma_b\ket{a_j} = \delta_{ij}$. Consider now the vectors $\ket{e_i}=\sigma_b\ket{a_i}$, which also form a basis of $\V$ with $\braket{a_i}{e_j}=\delta_{ij}$. Then, every vector $\ket{v}\in\V\otimes\C^d$ can be written as
    \begin{equation}
        \ket{v} = \sum_{j=0,1}\ket{e_j}\otimes(\bra{a_j}\otimes\one)\ket{v}.
    \end{equation}
    For $\ket{v} = \sigma\ket{a_ib}$, Eq.~\eqref{eq:condition} removes the term $j\neq i$, so that
    \begin{equation}
        \sigma\ket{a_ib} = \ket{e_i}\otimes\ket{f_i},\qquad\ket{f_i} = (\bra{a_i}\otimes\one)\sigma\ket{a_ib}.
    \end{equation}
    The vectors removed from $\sigma$ are therefore product vectors, and
    \begin{equation}
        \tau = \sum_{i=0,1}\ketbra{e_i}{e_i}\otimes\ketbra{f_i}{f_i},
    \end{equation}
    is separable. Therefore, by the properties of the subtraction, $\omega=\sigma-\tau$ is positive semidefinite and supported on $\V\otimes\W$.

    It remains to show that $\omega^{T_B}\geq 0$. From
    \begin{equation}
        (\bra{a_j}\otimes\one)\sigma^{T_B}\ket{a_ib^*} = \big[(\bra{a_i}\otimes\one)\sigma\ket{a_jb}\big]^*,
    \end{equation}
    which vanishes for $i\neq j$ by Eq.~\eqref{eq:condition} and equals $\ket{f_i^*}$ for $i=j$, we obtain that
    \begin{equation}
        \sigma^{T_B}\ket{a_ib^*} = \ket{e_i}\otimes\ket{f^*_i}.
    \end{equation}
    That is, the vectors to be removed from $\sigma^{T_B}\geq0$ are the partial conjugates of those removed from $\sigma$. Moreover, since $(\one\otimes\bra{b^*})\sigma^{T_B}(\one\otimes\ket{b^*})=\sigma_b$, the same basis $\ket{a_0}$, $\ket{a_1}$ serves for the subtraction along $\ket{b^*}$ from $\sigma^{T_B}$. This subtraction removes
    \begin{equation}
        \sum_{i=0,1}\ketbra{e_i}{e_i}\otimes\ketbra{f_i^*}{f_i^*} = \tau^{T_B},
    \end{equation}
    so that, by the properties of the subtraction, $\omega^{T_B} = \sigma^{T_B}-\tau^{T_B}\geq0$. Therefore, $\omega$ is PPT and supported on $\V\otimes\W\cong\C^2\otimes\C^{d-1}$. If $d\leq4$, it is separable, and so is $\sigma=\tau+\omega$.

    Conversely, suppose that $\tau$ is separable. Since $\tau$ has rank two, either $\tau = \ketbra{x}{x}\otimes Y$ or $\tau = X\otimes\ketbra{y}{y}$, where $X,Y$ are positive semidefinite of rank two, or it is the sum of two product projectors. In all cases, after diagonalizing $X$ or $Y$, we can end up writing
    \begin{equation}\label{eq:tau_proof}
        \tau = \sum_{k=0,1}\ketbra{x_ky_k}{x_ky_k}.
    \end{equation}
    Now take nonzero $\ket{a_0},\ket{a_1}\in\V$ with $\braket{x_1}{a_0}=\braket{x_0}{a_1}=0$. Since $\tau\ket{ab} = \sigma\ket{ab}$ for every $\ket{a}\in\V$, Eq.~\eqref{eq:tau_proof} gives
    \begin{equation}
        \sigma\ket{a_ib} = \tau\ket{a_ib} = \braket{x_i}{a_i}\braket{y_i}{b}\ket{x_iy_i},
    \end{equation}
    and therefore
    \begin{equation}
        (\bra{a_j}\otimes\one)\sigma\ket{a_ib} = \braket{x_i}{a_i}\braket{y_i}{b}\braket{a_j}{x_i}\ket{y_i},
    \end{equation}
    which vanishes for $j\neq i$. This is Eq.~\eqref{eq:condition}.
\end{proof}
For $d\geq5$, the remainder $\omega$ is a PPT state on $\V\otimes\W\cong\C^2\otimes\C^{d-1}$, and the same condition can be imposed again on it, with two new vectors of $\V$ and a new state $\ket{b'}\in\W$ of Bob. Each subtraction removes one dimension on Bob's side, and after $d-3$ of them one reaches $\C^2\otimes\C^3$. If it can be achieved, the projected state $\sigma$ is then separable, and Lemma~\ref{lem:projection} with $r=2$ gives $\SN(\rho)\leq d-1$.

For the first subtraction, Eq.~\eqref{eq:condition} involves only $\rho$, since $(\bra{a_i}\otimes\one)\sigma\ket{a_jb} = (\bra{a_i}\otimes\one)\rho\ket{a_jb}$ for $\ket{a_i},\ket{a_j}\in\V$. We can therefore turn the argument around. Instead of fixing $\V$, we look for nonzero $\ket{a_0},\ket{a_1},\ket{b}\in\C^d$ such that
\begin{equation}\label{eq:condrho}
    (\bra{a_0}\otimes\one)\rho\ket{a_1b} = (\bra{a_1}\otimes\one)\rho\ket{a_0b} = 0.
\end{equation}
Such $\ket{a_0}$ and $\ket{a_1}$ are linearly independent. Indeed, if $\ket{a_1}=\gamma\ket{a_0}$, it would happen that $\gamma\bra{a_0b}\rho\ket{a_0b}=0$, that is $\rho$ would have a product vector in its kernel. Taking $\V = \Span\{\ket{a_0},\ket{a_1}\}$ and $\ket{b}$ normalized, Proposition~\ref{prop:conditions} then applies to the projected state of Eq.~\eqref{eq:sigma}.

For $d=4$ a single subtraction suffices, and we record this case as a corollary
\begin{corollary}\label{cor:no_kernel}
    Let $\rho$ be a PPT state on $\C^4\otimes\C^4$ with no product vector in its kernel. If there are nonzero vectors $\ket{a_0},\ket{a_1},\ket{b}\in\C^4$ such that Eq.~\eqref{eq:condrho} holds, then $\SN(\rho)\leq 3$.
\end{corollary}

\noindent\emph{Existence of a subtraction.} By Corollary~\ref{cor:no_kernel}, the proof of Theorem~\ref{th:main} is reduced to showing that vectors satisfying Eq.~\eqref{eq:condrho} always exist. We show that at least a single subtraction can always be performed for every $d\geq 4$.
\begin{prop}\label{prop:existence}
    Let $d\geq4$. For every state $\rho$ on $\C^d\otimes\C^d$ there are nonzero $\ket{a_0},\ket{a_1},\ket{b}\in\C^d$ such that
    \begin{equation}
        (\bra{a_0}\otimes\one)\rho\ket{a_1b} = (\bra{a_1}\otimes\one)\rho\ket{a_0b} = 0.
    \end{equation}
\end{prop}
\begin{proof}
Since some of the unknowns enter these equations complex-conjugated, counting parameters does not settle the question~\cite{kiem_existence_2011,kiem_product_2015}. The existence follows, however, from a theorem of~\cite{kiem_product_2015} on product vectors with partial conjugates.

Write $\rho_{il,jm}=\bra{il}\rho\ket{jm}$ in the computational basis and, for $l=0,1,\dots,d-1$, define the vectors
\begin{align}
    \ket{\varphi_l} &= \sum_{i,j,m}\rho^*_{il,jm}\ket{ijm}, \\
    \ket{\chi_l} &= \sum_{i,j,m}\rho^*_{il,jm}\ket{jim},
\end{align}
in $\C^d\otimes\C^d\otimes\C^d$. Then
\begin{align}
    \bra{a_0l}\rho\ket{a_1b} = \braket{\varphi_l}{a_0^*a_1b},\;\,
    \bra{a_1l}\rho\ket{a_0b} = \braket{\chi_l}{a_0a_1^*b}.
\end{align}
Proposition~\ref{prop:existence} then asks for nonzero $\ket{a_0},\ket{a_1},\ket{b}\in\C^d$ such that, for every $l$,
\begin{equation}
    \ket{a_0^*}\otimes\ket{a_1}\otimes\ket{b} \perp\ket{\varphi_l},\qquad \ket{a_0}\otimes\ket{a_1^*}\otimes\ket{b} \perp\ket{\chi_l}.
\end{equation}
We may assume that the $\ket{\varphi_l}$ are linearly independent, and so are the $\ket{\chi_l}$. Otherwise, some of these conditions are redundant, which makes the problem easier. This is a system of the kind studied in~\cite{kiem_product_2015}, in which a product vector, with some of its factors complex-conjugated, has to be orthogonal to a given set of vectors. Since each vector on $\C^d$, up to scaling, has $d-1$ free complex parameters, the system has $N_U=3(d-1)$ number of unknowns, and the number of complex equations is $N_E=2d$, one for each $\ket{\varphi_l}$ and each $\ket{\chi_l}$. The existence of a solution depends on its associated matrix $\Sigma$, which has for each of the two conditions and one column for each of the three factors, with entry $-1$ if the factor is conjugated in that condition and $+1$ otherwise,
\begin{equation}
    \Sigma = \begin{pmatrix}
        -1 & 1 & 1 \\ 1 & -1 & 1
    \end{pmatrix}.
\end{equation}
Since $\Sigma$ has full rank and $N_U>N_E$ for $d\geq 4$, Theorem 1.1 of~\cite{kiem_product_2015} shows that the system has infinitely many solutions.
\end{proof}

For $d=4$, Proposition~\ref{prop:existence} provides the single subtraction that is needed. For $d=5$, it still guarantees that a first subtraction is always possible, leaving a PPT state $\omega$ on $\V\otimes\W\cong\C^2\otimes\C^4$. A second subtraction, however, has to be performed on $\omega$ within the subspace $\V$ fixed by the first one. With $\V$ fixed, Eq.~\eqref{eq:condition} for $\omega$ has $N_U=5$ unknowns and $N_E=8$ equations, and the theorem of~\cite{kiem_product_2015} no longer applies. Whether both subtractions can always be performed together remains open.

We now assemble the proof of Theorem~\ref{th:main}.
\begin{proof}[Proof of Theorem~\ref{th:main}]
    Let $\rho$ be a PPT state on $\C^4\otimes\C^4$. If $\rho$ has a product vector in its kernel, then $\SN(\rho)\leq3$ by Corollary~\ref{cor:kernel}. Otherwise, Proposition~\ref{prop:existence} gives nonzero $\ket{a_0},\ket{a_1},\ket{b}\in\C^4$ that satisfy Eq.~\eqref{eq:condrho}, and $\SN(\rho)\leq3$ by Corollary~\ref{cor:no_kernel},
\end{proof}

\emph{Conclusions}
We have presented a general framework based on the theory of $k-$positive maps to certify when PPT entangled states cannot have maximal SN. Applying the trivial lifting on the states instead of the maps, we have shown that, whenever there exists a separable projection of an arbitrary state in $\mathbb{C}^d\otimes\mathbb{C}^d$ into $\mathbb{C}^2\otimes\mathbb{C}^d$,  the  Schmidt Number of such state is upper bounded by $d-1$.  In this way  we certify that all PPT states on $\mathbb{C}^4\otimes\mathbb{C}^4$ have at most SN $3$. Equivalently, all $3$-positive maps from $\mathbb{C}^4$ to $\mathbb{C}^4$ are decomposable, confirming 
 Conjecture~\ref{conj:max_SN} for $d=4$. 
 
 Our approach, based on the trivial lifting technique, is constructive, and can be extended to higher dimensions. It reduces the problem of bounding the maximal Schmidt number to proving the existence of a solution to the full set of equations of Proposition~\ref{prop:conditions}. Our result is an upper bound. We have evidence that  this bound might not be tight in the symmetric subspace \cite{preparation}.

\noindent\emph{AI statement:} The results, proofs and editing of the manuscript has been performed without AI assistance except for correcting spelling and clarity. AI agent Claude Opus 5.5 (Antropic) guided us to \cite{kiem_existence_2011} which is pivotal in this work.

\noindent\emph{Acknowledgements.} AD and JRP acknowledge financial support
from Ministerio de Ciencia e Innovación of the Spanish
Government FPU23/02763   and FPU22/01511 respectively. We acknowledge support from the Spanish
MICINN grant PID2022-139099NBI00, with the sup-
port of FEDER funds, and the Generalitat de Catalunya
(SGR2025-07501).

% ---------------------------------------------------------------------------
% References (BibTeX with the APS style; expects references.bib)
% ---------------------------------------------------------------------------
\bibliographystyle{apsrev4-2}
\bibliography{references}

@article{Lee2026,
  author  = {Lee, Soojoon},
  title   = {Every two-ququart {PPT} state has {S}chmidt number at most three},
  journal = {arXiv:2612.11228},
  year    = {2026}
}

@article{HORODECKI1997333,
title = {Separability criterion and inseparable mixed states with positive partial transposition},
journal = {Physics Letters A},
volume = {232},
number = {5},
pages = {333-339},
year = {1997},
issn = {0375-9601},
doi = {https://doi.org/10.1016/S0375-9601(97)00416-7},
url = {https://www.sciencedirect.com/science/article/pii/S0375960197004167},
author = {Pawel Horodecki}
}

@article{PhysRevA.63.050301,
  title = {Schmidt-number witnesses and bound entanglement},
  author = {Sanpera, Anna and Bru{\ss{}}, Dagmar and Lewenstein, Maciej},
  journal = {Phys. Rev. A},
  volume = {63},
  issue = {5},
  pages = {050301(R)},
  numpages = {4},
  year = {2001},
  month = {Apr},
  publisher = {American Physical Society},
  doi = {10.1103/PhysRevA.63.050301},
  url = {https://link.aps.org/doi/10.1103/PhysRevA.63.050301}
}

@article{PhysRevLett.80.2261,
  title = {Separability and Entanglement of Composite Quantum Systems},
  author = {Lewenstein, Maciej and Sanpera, Anna},
  journal = {Phys. Rev. Lett.},
  volume = {80},
  issue = {11},
  pages = {2261--2264},
  numpages = {0},
  year = {1998},
  month = {Mar},
  publisher = {American Physical Society},
  doi = {10.1103/PhysRevLett.80.2261},
  url = {https://link.aps.org/doi/10.1103/PhysRevLett.80.2261}
}

@article{YANG2016233,
title = {All 2-positive linear maps from M3(C) to M3(C) are decomposable},
journal = {Linear Algebra and its Applications},
volume = {503},
pages = {233-247},
year = {2016},
issn = {0024-3795},
doi = {https://doi.org/10.1016/j.laa.2016.03.050},
url = {https://www.sciencedirect.com/science/article/pii/S0024379516300738},
author = {Yu Yang and Denny H. Leung and Wai-Shing Tang}
}

@article{PhysRevLett.121.200503,
  title = {High-Dimensional Entanglement in States with Positive Partial Transposition},
  author = {Huber, Marcus and Lami, Ludovico and Lancien, C{\'e}cilia and M{\"u}ller-Hermes, Alexander},
  journal = {Phys. Rev. Lett.},
  volume = {121},
  issue = {20},
  pages = {200503},
  numpages = {7},
  year = {2018},
  month = {Nov},
  publisher = {American Physical Society},
  doi = {10.1103/PhysRevLett.121.200503},
  url = {https://link.aps.org/doi/10.1103/PhysRevLett.121.200503}
}

@article{PhysRevA.61.062302,
  title = {Separability in $2\ifmmode\times\else\texttimes\fi{}N$ composite quantum systems},
  author = {Kraus, B. and Cirac, J. I. and Karnas, S. and Lewenstein, M.},
  journal = {Phys. Rev. A},
  volume = {61},
  issue = {6},
  pages = {062302},
  numpages = {10},
  year = {2000},
  month = {May},
  publisher = {American Physical Society},
  doi = {10.1103/PhysRevA.61.062302},
  url = {https://link.aps.org/doi/10.1103/PhysRevA.61.062302}
}

@article{kiem_existence_2011,
	title = {Existence of product vectors and their partial conjugates in a pair of spaces},
	volume = {52},
	issn = {0022-2488},
	url = {https://doi.org/10.1063/1.3663835},
	doi = {10.1063/1.3663835},
	number = {12},
	urldate = {2026-12-13},
	journal = {Journal of Mathematical Physics},
	author = {Kiem, Young-Hoon and Kye, Seung-Hyeok and Lee, Jungseob},
	month = dec,
	year = {2011},
	pages = {122201},
}

@article{kiem_product_2015,
	title = {Product {Vectors} in the {Ranges} of {Multi}-{Partite} {States} with {Positive} {Partial} {Transposes} and {Permanents} of {Matrices}},
	volume = {338},
	issn = {1432-0916},
	url = {https://doi.org/10.1007/s00220-015-2385-x},
	doi = {10.1007/s00220-015-2385-x},
	language = {en},
	number = {2},
	urldate = {2026-12-13},
	journal = {Communications in Mathematical Physics},
	author = {Kiem, Young-Hoon and Kye, Seung-Hyeok and Na, Joohan},
	month = sep,
	year = {2015},
	pages = {621--639},
}

@article{christandl2019,
  author        = {Christandl, Matthias and M{\"u}ller-Hermes, Alexander and Wolf, Michael M.},
  title         = {When Do Composed Maps Become Entanglement Breaking?},
  journal       = {Annales Henri Poincar{\'e}},
  volume        = {20},
  number        = {7},
  pages         = {2295--2322},
  year          = {2019},
  doi           = {10.1007/s00023-019-00774-7},
  eprint        = {1807.01266},
  archivePrefix = {arXiv},
  primaryClass  = {quant-ph}
}

@article{cariello2021,
  author        = {Cariello, Daniel},
  title         = {{S}chmidt rank constraints in quantum information theory},
  journal       = {Letters in Mathematical Physics},
  volume        = {111},
  number        = {3},
  pages         = {86},
  year          = {2021},
  doi           = {10.1007/s11005-021-01434-w},
  eprint        = {2004.04226},
  archivePrefix = {arXiv},
  primaryClass  = {math-ph}
}

@misc{park2026,
  author        = {Park, Sang-Jun},
  title         = {$k$-Positivity and high-dimensional bound entanglement under symplectic group symmetries},
  year          = {2026},
  doi           = {10.48550/arXiv.2602.09860},
  eprint        = {2602.09860},
  archivePrefix = {arXiv},
  primaryClass  = {quant-ph}
}

@misc{an2026,
  author        = {An, Junhyeong and Lee, Soojoon},
  title         = {A threshold for maximal {S}chmidt number from spectrum},
  year          = {2026},
  doi           = {10.48550/arXiv.2609.34255},
  eprint        = {2609.34255},
  archivePrefix = {arXiv},
  primaryClass  = {quant-ph}
}

@misc{johnston2026,
  author        = {Johnston, Nathaniel and Lovitz, Benjamin},
  title         = {{PPT} states of almost maximal {S}chmidt number},
  year          = {2026},
  doi           = {10.48550/arXiv.2609.11849},
  eprint        = {2609.11849},
  archivePrefix = {arXiv},
  primaryClass  = {quant-ph}
}

@article{krebs2024,
  author        = {Krebs, Robin and Gachechiladze, Mariami},
  title         = {High {S}chmidt Number Concentration in Quantum Bound Entangled States},
  journal       = {Physical Review Letters},
  volume        = {132},
  number        = {22},
  pages         = {220203},
  year          = {2024},
  doi           = {10.1103/PhysRevLett.132.220203},
  eprint        = {2402.12966},
  archivePrefix = {arXiv},
  primaryClass  = {quant-ph}
}

@article{krebs2026,
  author        = {Krebs, Robin and Gachechiladze, Mariami},
  title         = {Scaling bound entanglement through local extensions},
  journal       = {Physical Review A},
  volume        = {113},
  number        = {6},
  pages         = {062428},
  year          = {2026},
  doi           = {10.1103/tcq7-q96m},
  eprint        = {2509.07086},
  archivePrefix = {arXiv},
  primaryClass  = {quant-ph}
}

@article{Terhal2000,
  title = {Schmidt number for density matrices},
  author = {Terhal, Barbara M. and Horodecki, Pawe{\l{}}},
  journal = {Phys. Rev. A},
  volume = {61},
  issue = {4},
  pages = {040301(R)},
  numpages = {4},
  year = {2000},
  month = {Mar},
  publisher = {American Physical Society},
  doi = {10.1103/PhysRevA.61.040301},
  url = {https://link.aps.org/doi/10.1103/PhysRevA.61.040301}
}

@article{HORODECKI19961,
title = {Separability of mixed states: necessary and sufficient conditions},
journal = {Physics Letters A},
volume = {223},
number = {1},
pages = {1-8},
year = {1996},
issn = {0375-9601},
doi = {https://doi.org/10.1016/S0375-9601(96)00706-2},
url = {https://www.sciencedirect.com/science/article/pii/S0375960196007062},
author = {Michał Horodecki and Paweł Horodecki and Ryszard Horodecki}
}

@article{preparation,
  author        = {Romero-Pallej\`a, Jordi and Diebra, Arnau and Marconi, Carlo and Sanpera, Anna},
  title         = {In preparation},
  journal       = {},
  volume        = {},
  number        = {},
  pages         = {},
  year          = {In preparation},
  doi           = {},
  eprint        = {},
  archivePrefix = {},
  primaryClass  = {quant-ph}
}

@article{CYT16,
  author        = {Chen, L. and Yang, Y. and Tang, W.-S.},
  title         = {{Schmidt} number of bipartite and multipartite states under local projections},
  journal       = {Quantum Inf. Process.},
  volume        = {16},
  pages         = {75},
  year          = {2017},
  doi           = {10.1007/s11128-016-1501-y},
  eprint        = {1609.05100},
  archivePrefix = {arXiv}
}

@inproceedings{gurvits_classical_2003,
	location = {San Diego {CA} {USA}},
	title = {Classical deterministic complexity of Edmonds' Problem and quantum entanglement},
	isbn = {978-1-58113-674-6},
	url = {https://dl.acm.org/doi/10.1145/780542.780545},
	doi = {10.1145/780542.780545},
	eventtitle = {{STOC}03: The 35th Annual {ACM} Symposium on Theory of Computing},
	pages = {10--19},
	booktitle = {Proceedings of the thirty-fifth annual {ACM} symposium on Theory of computing},
	publisher = {{ACM}},
	author = {Gurvits, Leonid},
	urldate = {2024-08-02},
	date = {2003-06-09},
    year={2003},
	langid = {english},
}

@article{Horodecki1998,
  author  = {Horodecki, Micha{\l} and Horodecki, Pawe{\l} and Horodecki, Ryszard},
  title   = {Mixed-State Entanglement and Distillation: Is there a ``Bound'' Entanglement in Nature?},
  journal = {Phys. Rev. Lett.},
  volume  = {80},
  number  = {24},
  pages   = {5239--5242},
  year    = {1998},
  doi     = {10.1103/PhysRevLett.80.5239}
}

@article{palvertesi19,
  author  = {P{\'a}l, K{\'a}roly F. and V{\'e}rtesi, Tam{\'a}s},
  title   = {Class of genuinely high-dimensionally-entangled states with a positive partial transpose},
  journal = {Phys. Rev. A},
  volume  = {100},
  pages   = {012310},
  year    = {2019},
  doi     = {10.1103/PhysRevA.100.012310}
}

% ---------------------------------------------------------------------------
% Supplemental Material (usually submitted as a separate file)
% ---------------------------------------------------------------------------
% \clearpage
% \onecolumngrid
% \appendix
% \section*{Supplemental Material}
% \setcounter{equation}{0}
% \renewcommand{\theequation}{S\arabic{equation}}

\end{document}